# A Decomposition Method Based on Mixed Parameterization and Partial Identification

**Author: Changin Jeon**

Department of Social Welfare / Applied Big Data, Sungkonghoe University
Email: ngc1275@naver.com

## Abstract

Decomposition analysis is widely employed in statistics and the social sciences to attribute changes in an aggregate outcome to changes in its constituent factors. However, individual factor contributions may depend on the parameterization of the outcome function and the hierarchical relationships imposed among factors, even when alternative representations reproduce the same observed outcomes. This study proposes a decomposition method based on mixed parameterization and partial identification to address these problems. Möbius inversion and Harsanyi dividends are employed to distinguish the interaction components generated by counterfactual states from the rules governing their allocation. For dependent categorical factors, mixed parameterization separates marginal distributions from their association structure, providing a symmetric representation without requiring a particular conditional direction. When individual attribution cannot be uniquely justified, an invariant block-level contribution is obtained through the Owen value and a quotient game, and sharp bounds for individual contributions are derived under explicitly specified admissibility conditions. An empirical application uses Korean population and birth data classified by age, marital status, and employment status between 2000 and 2024. The results demonstrate substantial sensitivity to hierarchy and parameterization choices. Nevertheless, the combined contribution of marital and employment composition remains invariant across alternative complete parameterizations under a fixed coalition structure. Partial identification further distinguishes conclusions supported by the available information from those dependent on additional association assumptions. Controlled counterfactual experiments and retrospective reconstruction analyses illustrate the importance of aligning parameterization with the research objective. The proposed method provides a general framework for conducting and interpreting assumption-sensitive decomposition analyses across disciplines.

value

# 1. Introduction and Related Literature

## 1) Research motivation

In an earlier preprint, <A Limitation of Decomposition Analysis: Uncertainty in Factor Hierarchy> (Jeon, 2026a), I examined a fundamental limitation of decomposition analysis arising from the representation of its constituent factors. Although alternative mathematical representations may reproduce the same aggregate outcome, the factor-specific contributions obtained from those representations need not coincide. This dependence arises because different parameterizations define different counterfactual states when only a subset of factors is replaced. The present study extends that investigation by proposing a decomposition method designed to address uncertainty in the definition, parameterization, and hierarchical organization of factors. The earlier study is concerned primarily with the problems arising from factor representation, whereas the present study focuses on how such problems can be accommodated in methodological practice.

The initial motivation for this research came from reading Kim and Strobino (1984). Their study developed a decomposition method for situations in which two factors have different levels of relevance to the event under consideration. Unlike conventional symmetric decomposition methods, their approach explicitly recognizes the hierarchical relationships among factors. Reading their study prompted several questions. What should researchers do when there is insufficient substantive evidence to determine an appropriate parameterization? What if the research objective is clearly defined, but the choice between alternative conditional representations remains ambiguous? What if several competing hierarchical structures are scientifically plausible, yet the available observations do not establish which structure should be preferred? These questions are particularly important because the selection of a parameterization implicitly determines what is held constant when a particular factor changes. Consequently, a substantive decision concerning the definition of a factor may be embedded in the mathematical formulation before the decomposition is performed. This concern became more concrete while reading a printed issue of the *Korea Journal of Population Studies* that I received in 2026. Using Korean administrative data, Kye (2026) investigated the relationship between household labor income and fertility and analyzed fertility changes in relation to the female population, marital composition, and marital fertility across income groups.

Consider a decomposition in which the number of births is represented through age-specific female population size, marital composition, income-group composition, and fertility rates. Such a formulation may be expressed schematically as

$$B_t = \sum_a N_{at} \sum_m P_t(m \mid a) \sum_i P_t(i \mid a, m) F_t(a, m, i).$$

An observationally equivalent representation can instead condition marital composition on income:

$$B_t = \sum_a N_{at} \sum_i P_t(i \mid a) \sum_m P_t(m \mid a, i) F_t(a, m, i).$$

Both expressions reproduce the same observed joint distribution and aggregate number of births. Nevertheless, the counterfactual meaning of replacing marital composition differs between them. In the former, income composition within marital categories is held constant when marital composition is replaced. In the latter, the income distribution is held constant while marriage probabilities within income categories are replaced. The question that arose while reading Kye (2026) was therefore not whether a particular representation was necessarily inappropriate, but whether an alternative representation might yield substantially different contributions and how such differences should be interpreted. Similar questions arose from reading Lee (2012, 2018), particularly the analyses distinguishing highly educated and less educated women and examining the respective contributions of changes in marriage and marital fertility. When educational attainment and marital status are both included as independently replaceable factors, their joint distribution can be expressed either as $P(e)P(m \mid e)$ or as $P(m)P(e \mid m)$. Although both representations are observationally equivalent, they define different counterfactual population compositions. This distinction motivated an interest in determining how alternative parameterizations affect the magnitude and interpretation of factor contributions.

My interest in decomposition analysis has a personal history. In 2022, during a period in which I was not employed after graduating from high school, I read Lee's (2019) study on the decomposition of changes in the number of births and future projections. I began studying decomposition analysis by following the mathematical expressions presented in the article and attempting to reproduce similar calculations using Microsoft Excel. These exercises gradually developed into an interest in decomposition methodology itself. I subsequently entered a two-year college program in social welfare and later transferred to a four-year university, where I am currently pursuing a double major in Social Welfare and Big Data Applications. Following my transfer in 2026, I presented <Decomposition Analysis Using Harsanyi Dividends and Möbius Inversion: Hierarchy and Parameterization Uncertainty> at the 2026 Winter Conference of the Korean Statistical Society. That study examined hierarchy and parameterization dependence and introduced several approaches for mitigating their consequences. The present study extends and generalizes that investigation. Its objective is to develop a methodological framework that can be applied not only in demographic research but also in statistics, sociology, economics, and other disciplines in which aggregate changes are attributed to multiple interdependent factors.

## 2) Development of decomposition methods

Decomposition analysis has a long history in demographic, economic, and statistical research. Its fundamental objective is to attribute an observed difference in an aggregate outcome to changes in multiple underlying determinants. Consider the elementary outcome function $W = XY$, where $X$ and $Y$ are observed at periods 0 and 1. Writing $\Delta X = X_1 - X_0$ and $\Delta Y = Y_1 - Y_0$, the total change can be decomposed as

$$
\begin{aligned}
\Delta W &= \Delta X\, Y_0 + X_1 \Delta Y \\
&= Y_1 \Delta X + X_0 \Delta Y.
\end{aligned}
$$

The total change is identical in both expressions. However, the individual contributions depend on the replacement order because the interaction component $\Delta X \Delta Y$ is allocated differently. A symmetric decomposition is obtained by averaging the two replacement orders:

$$
\begin{aligned}
\phi_X &= \Delta X \frac{Y_0 + Y_1}{2}, \\
\phi_Y &= \Delta Y \frac{X_0 + X_1}{2}.
\end{aligned}
$$

Kitagawa (1955) established a classical demographic decomposition that separates changes in population composition from changes in rates. Cho and Retherford (1973) developed successive-replacement approaches in fertility research, and Das Gupta (1978, 1993) generalized the decomposition of differences into multiple components. Kim and Strobino (1984) extended this tradition by recognizing that substantive relationships among factors may justify asymmetric treatment. Their method is particularly important because it explicitly connects decomposition methodology with the substantive organization of explanatory factors. Within cooperative game theory, Shapley (1953) developed an allocation rule that averages marginal contributions over all possible participant orders. Shorrocks (2013) subsequently provided a unified framework for applying the Shapley value to decomposition analysis. Harsanyi's representation of cooperative games (Harsanyi, 1963) provides a complementary approach in which the total value of a game is expanded into elementary and higher-order interaction components. Biewen (2014) similarly developed a general decomposition into independent factor contributions and interaction effects. These approaches are useful because they distinguish the components of an aggregate change from the rules through which those components are allocated. The development of demographic decomposition has also extended beyond discrete replacement methods. Canudas Romo (2003) systematically examined demographic decomposition methods, and Horiuchi, Wilmoth, and Pletcher (2008) proposed a general method based on a model of continuous change. Under their framework, contributions are obtained by integrating the effects of changes in explanatory variables along a continuous path:

$$D_i = \int_0^1 \frac{\partial W\big(\mathbf{x}(s)\big)}{\partial x_i} \frac{dx_i(s)}{ds}\, ds.$$

This framework provides a general approach to decomposing changes in differentiable outcome functions. In energy and environmental economics, logarithmic mean Divisia index decomposition has become another important methodological tradition. Ang (2005, 2015) developed practical formulations of LMDI decomposition, while Ang, Huang, and Mu (2009) examined the properties and relationships among alternative index decomposition methods, including Divisia-based, Laspeyres-based, and Shapley-based approaches.

More recent developments demonstrate the continuing expansion of decomposition methodology. Lee et al. (2025) extended decomposition analysis to longitudinal disparities, incorporating the distribution of a modifier and its interactions with other covariates. Kim (2026) developed an approach for decomposing Shapley additive explanations in stacking models. These studies illustrate the continuing importance of methodological development in decomposition across different statistical settings.

In Korean demographic research, decomposition analysis has been extensively employed to investigate fertility decline. Lee (2012, 2018, 2019, 2023) examined the contributions of changes in marriage, marital fertility, female population size, and parity-specific fertility. Kye, Yoo, and Choi (2022) analyzed marital fertility through a marriage-duration approach, while Kye (2026) incorporated household labor income into the analysis of fertility changes. These applications provide substantive examples in which the definition and organization of interdependent factors are methodologically important.

### 3) Hierarchy uncertainty, parameterization uncertainty, and identification

Two distinct sources of dependence must be distinguished: **Hierarchy uncertainty** concerns the allocation of contributions when alternative precedence relationships among already-defined factors are considered. **Parameterization uncertainty** concerns the definition of the factors themselves and the construction of intermediate counterfactual states. In the earlier study (Jeon, 2026a), the term hierarchy uncertainty was used to describe uncertainty arising from alternative orders of conditional factorization. In the present study, this phenomenon is classified as parameterization uncertainty, while hierarchy uncertainty is reserved for uncertainty regarding precedence constraints imposed on factor replacement orders under a fixed parameterization. Suppose that the same outcome $W$ is expressed through two equivalent representations,

$$W = f(x_1, \ldots, x_n) = g(z_1, \ldots, z_k).$$

The equality of the outcome functions at the observed endpoints does not imply that their intermediate counterfactual outcomes are equal. Consequently, even an allocation rule satisfying symmetry and efficiency cannot generally guarantee parameterization-invariant individual contributions. Several methodological traditions are directly relevant to this problem. Faigle and Kern (1992) generalized cooperative-game allocation to situations involving precedence constraints. Owen (1977) developed a value for games with a predetermined coalition structure. The former restricts admissible participant orders, whereas the latter distinguishes allocation between groups from allocation within groups. These are conceptually different operations. Dietzenbacher and Los (1998, 2000) investigated sensitivity in structural decomposition analysis and problems arising when determinants are dependent. Their work is important because it demonstrates that the representation and dependence structure of determinants can influence decomposition results. Rothe (2012) investigated identification of distributional policy effects arising from counterfactual changes in covariate distributions. Rothe (2015) subsequently proposed a decomposition of the composition effect into contributions from marginal distributions, their interactions, and changes in dependence patterns. The latter study provides an important foundation for separating marginal and dependence effects in distributional decomposition. Elbers (2023) proposed a decomposition of changes in segregation that distinguishes contributions from marginal distributions and changes in the association structure. His approach employs odds ratios, iterative proportional fitting, and Shapley-based averaging. It therefore provides a particularly relevant methodological precedent for the mixed-parameterization component of the present study. The present study builds upon these developments rather than claiming novelty for the individual mathematical tools. Its focus is to integrate mixed parameterization, hierarchy-sensitive allocation, invariant block-level attribution, and partial identification into a general decomposition procedure.

In particular, the method accommodates outcomes defined not only by a joint distribution but also by a separate state-specific response function. This distinction makes it possible to investigate how uncertainty in the dependence structure of explanatory factors interacts with the response associated with each joint state. The proposed framework addresses four related questions:

1. How does the selection of hierarchy affect the allocation of interactions among factors?

2. How should dependent factors be parameterized when a particular conditional direction cannot be adequately justified?

3. Which contributions remain invariant across alternative parameterizations?

4. What ranges of individual contributions can be identified when intermediate joint distributions are not uniquely determined?

## 2. Proposed Decomposition Method

### 1) Counterfactual set functions and Harsanyi dividends

Let $\mathcal{N} = \{1, \ldots, n\}$ denote the set of factors determining an aggregate outcome. For each subset $S \subseteq N$, define $v(S)$ as the counterfactual outcome obtained by replacing the factors belonging to $S$ with their comparison-period values and retaining the remaining factors at their reference-period values. Consequently, $v(\emptyset) = W_0$, $v(\mathcal{N}) = W_1$, and $\Delta W = v(\mathcal{N}) - v(\emptyset)$.

Möbius inversion defines the Harsanyi dividend associated with a subset $T \subseteq N$:

$$d(T) = \sum_{S \subseteq T} (-1)^{|T|-|S|} v(S).$$

The inverse representation is

$$v(S) = \sum_{T \subseteq S} d(T).$$

Hence, the total observed change is the sum of all nonempty dividends:

$$\Delta W = \sum_{\emptyset \neq T \subseteq \mathcal{N}} d(T).$$

A singleton dividend represents an isolated factor change evaluated at the reference state. Dividends associated with larger subsets represent interaction components. For example, in the function $W = XY$,

$$\begin{aligned}
d(\{X\}) &= \Delta X \, Y_0, \\
d(\{Y\}) &= X_0 \Delta Y, \\
d(\{X, Y\}) &= \Delta X \Delta Y.
\end{aligned}$$

The Shapley value allocates each interaction component equally among its constituent factors:

$$\phi_i = \sum_{T \ni i} \frac{d(T)}{|T|}.$$

This representation is particularly useful because the interaction structure and its allocation can be examined separately.

## 2) Hierarchy-sensitive attribution

Let $\pi$ denote a replacement order, and let $S_i(\pi)$ denote the set of factors preceding factor $i$. The marginal contribution of factor $i$ under order $\pi$ is $c_i(\pi) = v(S_i(\pi) \cup \{i\}) - v\left(S_i(\pi)\right)$. Suppose that a hierarchy $h$ determines a set of admissible replacement orders $\Omega_h$. The hierarchy-constrained contribution is

$$
\begin{aligned}
\phi_i^{(h)} &= \frac{1}{|\Omega_h|} \sum_{\pi \in \Omega_h} c_i(\pi) \\
&= \sum_{T \ni i} d(T) q_{T,i}^{(h)},
\end{aligned}
$$

where $q_{T,i}^{(h)}$ denotes the proportion of admissible replacement orders in which factor $i$ is the last member of $T$ to be replaced. Under unrestricted replacement, $q_{T,i} = 1/|T|$, yielding the ordinary Shapley value. Accordingly, when the parameterization is fixed, changing the hierarchy modifies the allocation probabilities $q_{T,i}^{(h)}$, rather than the underlying Harsanyi dividends. Hierarchy sensitivity can be quantified through the law of total variance. Let $H$ denote a candidate hierarchy selected according to specified weights. Then

$$
\underbrace{\mathrm{Var}(c_i)}_{V_i^{\mathrm{total}}} = \underbrace{E_H[\mathrm{Var}(c_i \mid H)]}_{V_i^{\mathrm{within}}} + \underbrace{\mathrm{Var}_H[E(c_i \mid H)]}_{V_i^{\mathrm{between}}}.
$$

The proportion attributable to differences between hierarchies is $R_i = 100 \frac{V_i^{\mathrm{between}}}{V_i^{\mathrm{total}}}$.

This quantity measures the sensitivity of factor contributions to the hierarchy specifications under consideration. It is a deterministic specification-sensitivity measure rather than a sampling variance. Time reversal also requires consideration. For unrestricted Shapley decomposition, exchanging the reference and comparison periods reverses the signs of all contributions. For constrained decomposition, this property holds when the precedence relations are reversed together with the direction of comparison: $\phi_i^{10,h^{\mathrm{op}}} = -\phi_i^{01,h}$. The reverse hierarchy $h^{\mathrm{op}}$ therefore provides a coherent counterpart to the original forward hierarchy.

## 3) Mixed parameterization of dependent factors

Consider an aggregate outcome defined as

$$W_t = N_t \sum_{a} A_{at} \sum_{m,e} P_t(m, e \mid a) F_t(a, m, e).$$

Here, $N_t$ denotes population size, $A_{at}$ denotes the population share of age or stratum $a$, and $F_t(a, m, e)$ denotes a state-specific response. In the empirical application, $m$ and $e$ represent marital and employment status, respectively, and the response represents fertility intensity. Two conventional conditional parameterizations are

$$\begin{aligned} P_t(m, e \mid a) &= P_t(m \mid a) P_t(e \mid a, m) \\ &= P_t(e \mid a) P_t(m \mid a, e). \end{aligned}$$

These expressions reproduce the same observed joint distribution. However, replacing one factor while holding the other constant does not represent the same counterfactual operation. The marriage-first parameterization holds employment probabilities within marital states fixed when the marital margin is replaced. The employment-first parameterization instead holds the employment margin fixed when marriage probabilities within employment states are replaced. When the research objective concerns the respective marginal distributions and their association, neither conditional direction needs to be given priority. A mixed parameterization can instead be introduced. Let $p_{me}$ denote the four cell probabilities within a particular stratum and period. Define

$$\begin{aligned} M &= p_{10} + p_{11}, \\ E &= p_{01} + p_{11}, \\ C &= \log\left(\frac{p_{11} p_{00}}{p_{10} p_{01}}\right). \end{aligned}$$

The parameters $M$ and $E$ represent the marginal probabilities, while $C$ represents the log odds ratio. Writing $q = p_{11}$, the joint distribution becomes

| $M/E$ | $E = 0$ | $E = 1$ |
| --- | --- | --- |
| $M = 0$ | $1 - M - E + q$ | $E - q$ |
| $M = 1$ | $M - q$ | $q$ |

The feasible values of $q$ satisfy the Fréchet bounds

$$\max(0, M + E - 1) \leq q \leq \min(M, E).$$

For strictly interior margins and positive cell probabilities, the association parameter determines $q$ through $q(1 - M - E + q) = e^C (M - q)(E - q)$.

The log odds ratio is strictly increasing in $q$ over the interior of the feasible interval. Therefore, for any $M, E \in (0,1)$ and finite $C$, a unique positive joint distribution exists. This property is known as variation independence. It makes the mixed parameterization particularly suitable for decomposition because the margins and association may be replaced independently while preserving the feasibility of the reconstructed distribution. The theoretical basis of mixed parameterization can be found in exponential-family and categorical-data models (Barndorff-Nielsen, 1978; Bergsma and Rudas, 2002). Its use in decomposing marginal and association changes is closely related to Elbers (2023). The principal methodological advantages are as follows:

- The two marginal distributions are defined symmetrically.
- Association changes are represented by a separate factor.
- Intermediate joint distributions remain feasible under arbitrary replacements of strictly interior margins and finite log odds ratios.
- The interpretation of each factor is explicitly defined by the quantities held constant.

However, the choice of mixed parameterization is justified by its counterfactual meaning and mathematical feasibility, rather than by an assumption that the odds ratio must represent the true social mechanism.

### 4) An identified core through block-level decomposition

When alternative parameterizations yield different definitions of individual factors, it may nevertheless be possible to identify a common combined contribution. Let $B$ denote a block containing all factors describing the marital–employment joint distribution. Under the conditional parameterizations, $B$ consists of two coordinates. Under mixed parameterization, it consists of $M, E, C$. Define a block-collapse map $Q$ that retains only counterfactual states in which all members of $B$ remain at their reference-period values or are simultaneously replaced by their comparison-period values. For two complete parameterizations $v^{(1)}$ and $v^{(2)}$ reproducing the same endpoint joint distributions, $Qv^{(1)} = Qv^{(2)}$, provided that the remaining factors have identical definitions.

The equality follows because the within-block intermediate states are excluded from the quotient game. All retained states therefore contain the same observed joint distribution under both parameterizations. For two within-block factors and three outside factors, $Q$ maps a game with $2^5 = 32$ coordinates to a quotient game with $2^4 = 16$ coordinates. Let $R = v^{(2)} - v^{(1)}$ denote the difference game. The preceding equality implies that $QR = 0$, or equivalently, $R \in \ker Q$. The kernel of $Q$ consists of differences in intermediate counterfactual states that do not affect the quotient game. Under a common coalition structure, the Owen value satisfies $\sum_{i \in B} \mathrm{Owen}_i(v) = \mathrm{Shapley}_B(Qv)$.

The sum of the Owen contributions within the block is therefore identical to the Shapley contribution of the collapsed block. This follows by telescoping contributions within each block before averaging over block orders. Accordingly, the combined contribution remains invariant across alternative within-block parameterizations, as do the contributions of the outside singleton blocks. This result provides an identified core: a contribution that can be reported without selecting a particular conditional representation within the block. Importantly, this invariance is conditional on the specified coalition structure and allocation rule. Changing the coalition structure may alter not only the contributions assigned within the block but also the contributions assigned to factors outside the block. The identified core is therefore invariant to within-block parameterization, rather than invariant to every possible decomposition specification.

### 5) Partial identification of individual contributions

The preceding mixed parameterization specifies association explicitly. However, a researcher may instead wish to divide the combined contribution between two marginal factors without introducing association as a separately reported factor. In that case, the two marginal distributions do not uniquely determine the intermediate joint distributions. Let $q_{10,a}$ denote the joint probability $p_{11}$ in the intermediate state where only the marital margin is replaced, and let $q_{01,a}$ denote the corresponding probability when only the employment margin is replaced. The observed endpoints are known, whereas these intermediate probabilities remain unspecified. The aggregate response associated with a binary joint distribution can be written as

$$
\begin{aligned}
\sum_{m,e} p_{me} F_{me} = {} & F_{00} + M(F_{10} - F_{00}) \\
& + E(F_{01} - F_{00}) + \kappa q,
\end{aligned}
$$

where $\kappa = F_{00} - F_{01} - F_{10} + F_{11}$.

The coefficient $\kappa$ measures the interaction between marital status and employment status in the response function. When $\kappa = 0$, the expected response is determined by the two margins alone. When $\kappa \neq 0$, the dependence structure also influences the outcome. Under fixed Owen allocation, the marital contribution can be expressed in the affine form

$$
\phi_M = c + \sum_{a} \beta_a \left( q_{10,a} - q_{01,a} \right),
$$

where $c$ is determined by known components, and $\beta_a$ incorporates population size, stratum composition, the response interaction, and the Owen weights.

More specifically, let $K = \{N, A, F\}$, and let $S \subseteq K$ denote the outside factors replaced before the marital–employment block. Then

$$\beta_a = \frac{1}{2} \sum_{S \subseteq K} \frac{|S|!\,(3 - |S|)!}{4!} N_{s_N} A_{a,s_A} \kappa_{a,s_F},$$

where $s_j = 1$ if $j \in S$, and $s_j = 0$ otherwise. Suppose that the allowable intermediate probabilities satisfy

$$\mathcal{A} = \prod_a \left( I_{10,a} \times I_{01,a} \right),$$

with each interval defined by explicitly specified admissibility conditions. The sharp lower and upper bounds are

$$L_M = c + \sum_a \left[ \min_{q \in I_{10,a}} \beta_a\, q - \max_{q \in I_{01,a}} \beta_a\, q \right],$$

$$U_M = c + \sum_a \left[ \max_{q \in I_{10,a}} \beta_a\, q - \min_{q \in I_{01,a}} \beta_a\, q \right].$$

These bounds are sharp relative to the specified admissible set because the contribution is an affine function of the intermediate probabilities and each extremum can be attained by admissible choices. The corresponding employment bounds follow from the efficiency of the block-level allocation:

$$L_E = \phi_B - U_M, \qquad U_E = \phi_B - L_M.$$

The joint identified set is therefore

$$\{(\phi_M, \phi_E) : L_M \leq \phi_M \leq U_M,\ \phi_M + \phi_E = \phi_B\}.$$

Importantly, the width of the identified interval has a simple expression:

$$U_M - L_M = \sum_a |\beta_a| \left( w_{10,a} + w_{01,a} \right),$$

where $w_{s,a}$ is the width of the corresponding admissible interval. The width of the identification interval depends jointly on uncertainty about the intermediate association structure and the sensitivity of the response function to that structure. The use of Fréchet bounds is well established in probability theory and in the literature on data combination and partial identification (Fréchet, 1951; Ridder and Moffitt, 2007; Fan, Sherman, and Shum, 2014). Here, these principles are applied to the intermediate counterfactual distributions governing decomposition contributions.

### 6) Admissibility conditions and the proposed analytical procedure

The broadest feasible interval under the stipulated marginal-replacement model is the Fréchet interval. A researcher may adopt stronger conditions when substantive or empirical evidence supports restrictions on association. For an association measure $\theta$, define

$$
\begin{aligned}
I_{s,a}^{\theta} = \{q \in I_{s,a}^{F}: & \min(\theta_{0a}, \theta_{1a}) \\
& \leq \theta\left(q; M_{s,a}, E_{s,a}\right) \\
& \leq \max(\theta_{0a}, \theta_{1a})\}.
\end{aligned}
$$

This condition requires the intermediate association to lie between its observed endpoint values. The odds ratio is particularly convenient because of its variation independence. Alternative association measures, including the phi coefficient and lift, may not remain feasible under arbitrary marginal replacements. A further coherence requirement concerns unchanged factors. If a factor has not changed between the two periods, an appropriately defined counterfactual replacement of that factor should not create an additional change. Unrestricted Fréchet feasibility alone does not guarantee this property. It can permit association changes even when the observed joint distribution is unchanged. Between-period association restrictions and exact endpoint anchoring provide more informative admissibility conditions. When both margins remain unchanged but association changes, a two-factor marginal representation cannot simultaneously preserve efficiency and assign zero contributions to both unchanged margins. This observation supplies a structural justification for treating association as a separate factor in mixed parameterization. The proposed analytical procedure can therefore be summarized as follows.

| Step | Analytical procedure |
| --- | --- |
| 1 | Define the research objective and what should remain constant during each factor replacement. |
| 2 | Construct complete and feasible parameterizations of dependent factors. |
| 3 | Use mixed parameterization when the scientific objective concerns separate marginal and association changes. |
| 4 | Examine hierarchy sensitivity using unrestricted and substantively justified constrained allocations. |
| 5 | Identify invariant block-level contributions across alternative parameterizations. |
| 6 | Obtain sharp bounds when individual contributions remain partially identified under the chosen factor definitions. |
| 7 | Report point contributions, identified intervals, and their underlying assumptions separately. |

The general counterfactual-game formulation and block-allocation principle are applicable to arbitrary outcome functions. For multilevel categorical variables, fixed margins define a transportation polytope, and analogous identification bounds can be obtained through constrained optimization. When the outcome is affine in the unknown cell probabilities, linear optimization provides a direct extension of the binary formulation.

## 3. Empirical Application and Controlled Experiments

### 1) Data and outcome function

The empirical application employs harmonized Korean population and birth data derived from the Economically Active Population Survey and Vital Statistics Survey for 2000–2024. The analysis is conducted separately on paternal- and maternal-basis data for ages 20–49, classified by five-year age groups, marital status, and employment status. The paternal- and maternal-basis analyses classify births according to the respective parent's characteristics. They should not be interpreted as counts of male and female newborns. The outcome function is specified using six factor blocks:

| Factor | Definition |
|---|---|
| $N$ | Population size |
| $A$ | Age composition |
| $M$ | Marginal marital composition |
| $E$ | Marginal employment composition |
| $C$ | Marital–employment association |
| $F$ | State-specific fertility intensity |

All representations reproduce the observed endpoint birth totals.

**Table 1. Observed changes in births, 2000–2024**

| Basis | 2000 | 2024 | Change |
| --- | --- | --- | --- |
| Paternal | 622,464 | 218,202 | −404,262 |
| Maternal | 629,783 | 228,937 | −400,846 |

## 2) Hierarchy uncertainty

Four alternative hierarchy specifications are considered.

| Hierarchy | Precedence constraints | Admissible orders |
| --- | --- | --- |
| H0 | None | 720 |
| H1 | $M, E \prec C$ | 240 |
| H2 | $M, E \prec C \prec F$ | 60 |
| H3 | $M, E \prec C$, $M, E \prec F$ | 120 |

The symbol $\prec$ indicates a precedence restriction on factor replacement. Population size and age composition remain unrestricted in all four specifications.

**Table 2. Factor contributions under alternative hierarchies**

| Basis | Factor | H0 | H1 | H2 | H3 |
| --- | --- | --- | --- | --- | --- |
| Paternal | N | −35,620 | −32,500 | −31,534 | −31,419 |
| | A | −21,040 | −19,021 | −18,554 | −18,446 |
| | M | −278,209 | −296,301 | −338,487 | −338,487 |
| | E | −2,190 | −2,427 | −3,204 | −3,204 |
| | C | −163 | −468 | 402 | −178 |
| | F | −67,039 | −53,547 | −12,886 | −12,529 |
| Maternal | N | −51,183 | −46,806 | −41,762 | −42,906 |
| | A | −38,509 | −35,057 | −31,769 | −32,475 |
| | M | −266,408 | −279,249 | −290,028 | −290,028 |
| | E | −40,605 | −55,933 | −98,644 | −98,644 |
| | C | −16,419 | −2,890 | −21,565 | −9,115 |
| | F | 12,277 | 19,088 | 82,922 | 72,322 |

*Note:* Contributions are rounded to the nearest birth. Unrounded contributions satisfy efficiency within numerical precision.

Marital composition represents the largest negative contribution across all hierarchy specifications. Nevertheless, the magnitude of the marital contribution varies substantially with hierarchy. On the paternal basis, the marital contribution changes from approximately −278,209 births under unrestricted Shapley allocation to −338,487 births under H2 and H3. On the maternal basis, employment-related contributions change from −40,605 to −98,644 births. Variation in fertility intensity also exhibits pronounced hierarchy sensitivity. These findings demonstrate that the adoption of precedence restrictions can substantially alter the attribution of a fixed aggregate change.

**Figure 1. Factor Contributions Under Alternative Precedence Hierarchies, 2000–2024.**

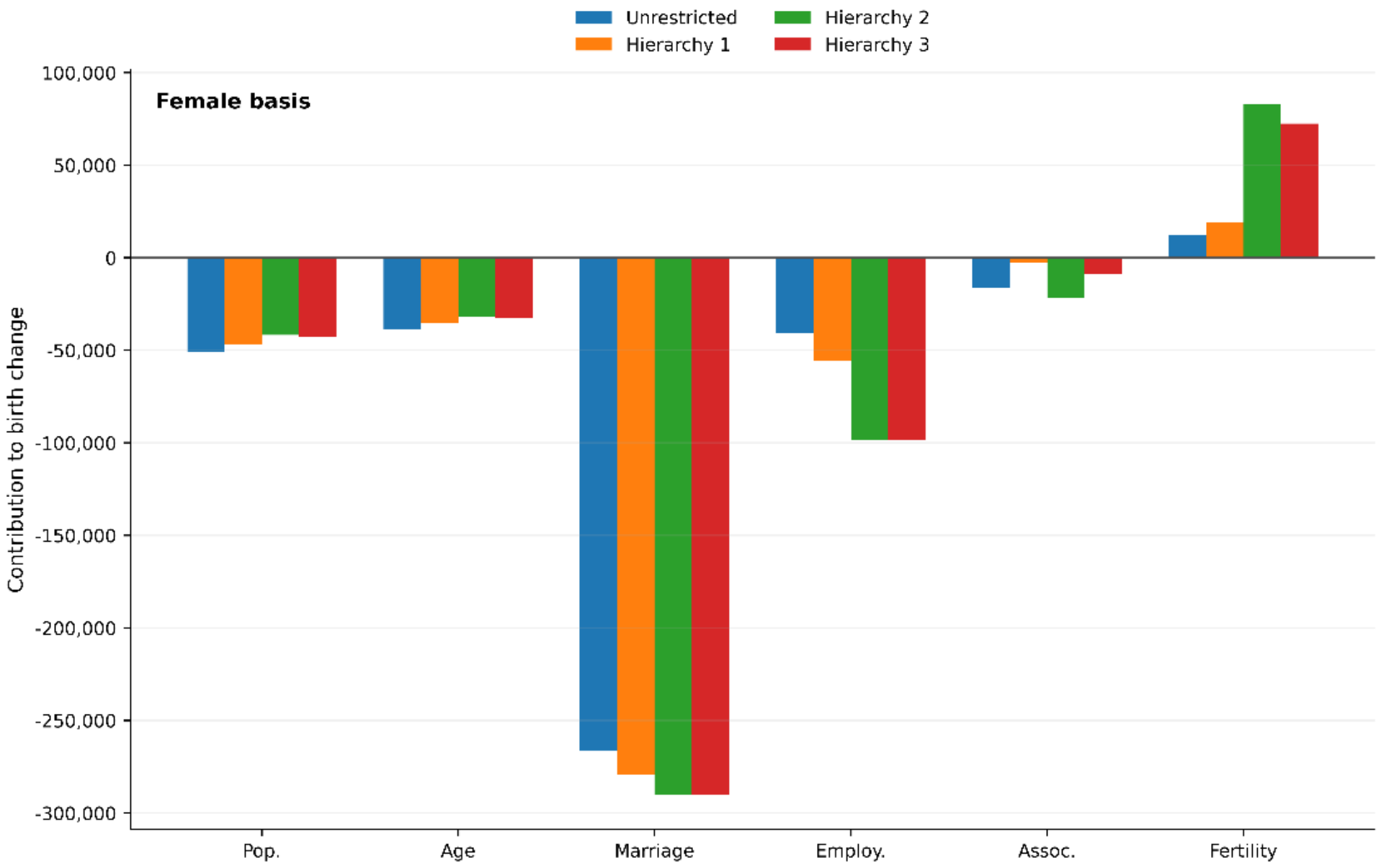

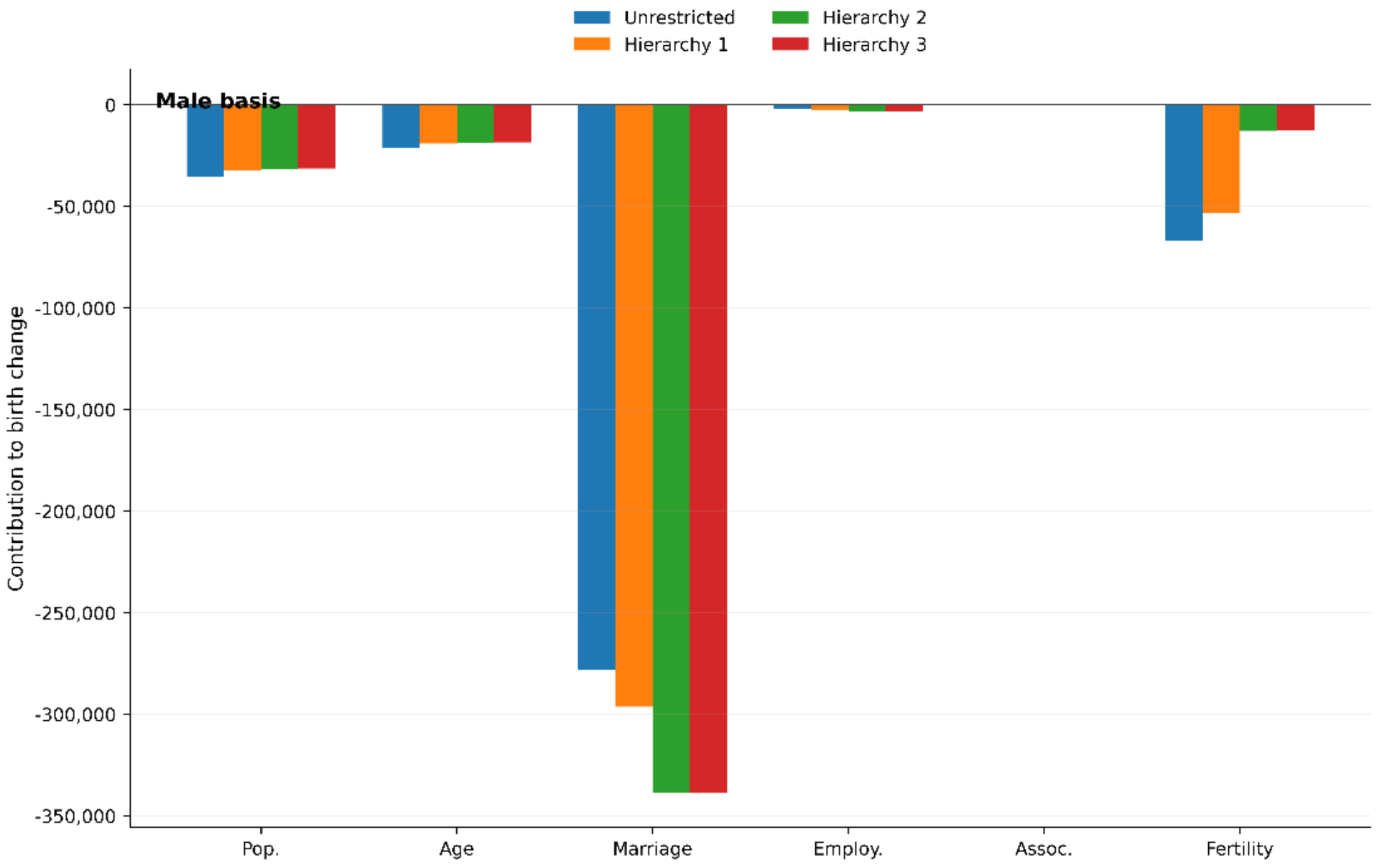

The within- and between-hierarchy variance components are presented in Table 3.

**Table 3. Hierarchy sensitivity diagnostics**

| Factor | Paternal within SD | Paternal between SD | Between share (%) | Maternal within SD | Maternal between SD | Between share (%) |
| --- | --- | --- | --- | --- | --- | --- |
| N | 14,397 | 485 | 0.11 | 20,759 | 2,159 | 1.07 |
| A | 9,809 | 249 | 0.06 | 17,859 | 1,413 | 0.62 |
| M | 37,102 | 19,887 | 22.32 | 51,533 | 5,081 | 0.96 |
| E | 1,798 | 366 | 3.99 | 54,690 | 20,134 | 11.94 |
| C | 445 | 362 | 39.81 | 9,638 | 7,764 | 39.36 |
| F | 30,516 | 19,252 | 28.47 | 44,354 | 27,931 | 28.40 |

*Note:* The reported hierarchy averages and between-hierarchy standard deviations correspond to equal weights across H1–H3, with H0 retained as the unrestricted reference.

The association factor exhibits the largest proportional between-hierarchy variation, accounting for 39.81% and 39.36% of total variance in the paternal- and maternal-basis analyses, respectively. Fertility intensity exhibits the second-largest proportions. For every factor, within-hierarchy variation exceeds between-hierarchy variation. This finding supports averaging across admissible orders rather than relying on an individual replacement order. At the same time, the magnitude of between-hierarchy variation demonstrates that averaging does not eliminate the consequences of choosing a particular hierarchy.

**Figure 2. Within- and Between-Hierarchy Variation in Factor Contributions.**

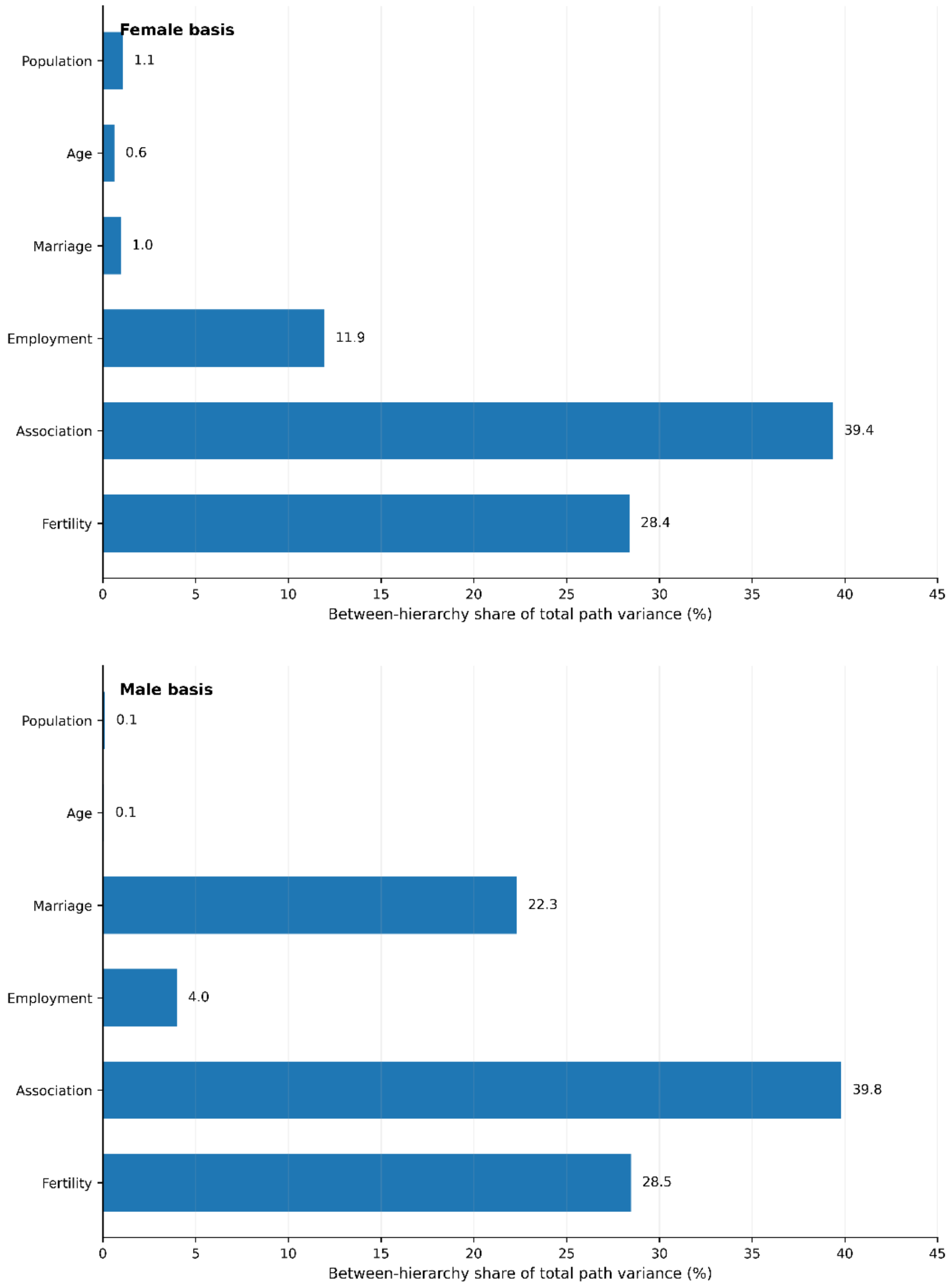

### 3) Alternative parameterizations and invariant block contributions

The three complete parameterizations are compared under unrestricted Shapley allocation.

**Table 4. Comparison of factor contributions across parameterizations**

| Basis | Factor | Marriage-first | Employment-first | Mixed |
| --- | --- | --- | --- | --- |
| Paternal | N | −35,643 | −35,515 | −35,620 |
| | A | −21,050 | −20,951 | −21,040 |
| | M-related | −279,475 | −268,584 | −278,209 |
| | E-related | −467 | −13,317 | −2,190 |
| | C | — | — | −163 |
| | F | −67,626 | −65,895 | −67,039 |
| Maternal | N | −51,282 | −51,197 | −51,183 |
| | A | −38,600 | −38,595 | −38,509 |
| | M-related | −279,609 | −258,014 | −266,408 |
| | E-related | −41,905 | −61,443 | −40,605 |
| | C | — | — | −16,419 |
| | F | 10,549 | 8,403 | 12,277 |

The magnitude of the difference between the two conditional parameterizations is approximately 10,891 births for marriage-related contributions and 12,850 births for employment-related contributions on the paternal basis. The corresponding differences on the maternal basis are approximately 21,595 and 19,539 births. These differences reflect changes in factor definitions and counterfactual distributions, rather than numerical inaccuracies. Möbius inversion provides an additional diagnostic. Defining $R(S) = v^{(2)}(S) - v^{(1)}(S)$, the difference between the Harsanyi dividends of the two representations is precisely the Harsanyi dividend of the difference game. In the empirical application, first-order components account for 89.67% and 91.20% of the sum of squared difference-dividend coordinates for the paternal- and maternal-basis analyses, respectively. Second-order components account for another 10.17% and 8.46%. The results indicate that much of the difference originates in the construction of isolated factor replacements, although interaction terms also contribute to the final attribution differences. After the marital and employment structure is collapsed into a single block, the quotient games coincide.

**Table 5. Identified block-level decomposition**

| Factor | Paternal basis | Maternal basis |
| --- | --- | --- |
| Population size | −35,650.68 | −52,030.09 |
| Age composition | −21,050.24 | −39,220.74 |
| Marital–employment block | −280,202.29 | −303,880.12 |
| Fertility intensity | −67,358.78 | −5,715.05 |
| **Total change** | **−404,262.00** | **−400,846.00** |

*Note*: Invariance holds across alternative within-block parameterizations under the same coalition structure and Owen allocation. These contributions need not coincide with ordinary Shapley contributions calculated without factor grouping.

The combined marital–employment contribution accounts for approximately 69.3% of the paternal-basis decline and 75.8% of the maternal-basis decline. These contributions are invariant across the complete parameterizations under the fixed coalition structure. The result provides an identified component of decomposition that does not require a conditional direction to be selected within the marital–employment block. An important result concerns the contribution of fertility intensity in the maternal-basis analysis. Under unrestricted Shapley allocation without factor grouping, the fertility contribution is positive across all three parameterizations, ranging from approximately 8,403 to 12,277 births. Under the grouped Owen allocation, however, the corresponding contribution becomes negative, at approximately −5,715 births. This sign reversal does not contradict parameterization invariance. Rather, it arises because grouping factors changes the allocation of interaction components involving both within-block and outside-block factors. The result illustrates that the identified core is conditional on the specified coalition structure and should not be interpreted as an attribution that is independent of all allocation rules.

### 4) Partial-identification results

Table 6 presents identification bounds for marital and employment contributions under the two-margin definition and fixed Owen allocation.

**Table 6. Identification bounds for individual contributions**

| Basis | Admissibility condition | Marriage interval | Employment interval | Width |
|---|---|---|---|---|
| Paternal | Fréchet outer | [−288,946, −262,708] | [−17,494, 8,743] | 26,238 |
| | OR between endpoints | [−278,429, −277,905] | [−2,297, −1,773] | 524 |
| | Phi between endpoints | [−277,554, −276,066] | [−4,136, −2,649] | 1,487 |
| | Lift between endpoints | [−279,999, −275,595] | [−4,607, −203] | 4,404 |
| Maternal | Fréchet outer | [−295,964, −218,355] | [−85,525, −7,916] | 77,609 |
| | OR between endpoints | [−270,604, −258,310] | [−45,570, −33,276] | 12,294 |
| | Phi between endpoints | [−273,334, −253,855] | [−50,025, −30,546] | 19,479 |
| | Lift between endpoints | Infeasible | Infeasible | — |

The Fréchet outer interval is approximately 2.96 times wider on the maternal basis than on the paternal basis. Its width corresponds to approximately 19.36% and 6.49% of the respective total birth declines. On the paternal basis, the sign of the employment contribution is not identified under Fréchet feasibility alone. Under the additional condition that association lies between observed endpoint values, however, every feasible association specification considered produces a negative employment contribution. On the maternal basis, both marginal contributions remain negative even under the broader Fréchet outer interval. These results distinguish conclusions supported by broad feasibility conditions from those requiring additional association restrictions. The width formula was also numerically verified by scaling the response interaction. Reducing $\kappa$ by one-half reduced the interval width by one-half, while setting $\kappa = 0$ eliminated the width entirely. This result follows directly from the derived expression for the width of the identification interval and provides a practical diagnostic: uncertainty about intermediate dependence affects factor contributions only to the extent that the outcome is sensitive to that dependence.

### 5) Controlled experiments

Controlled counterfactual experiments were conducted to investigate the relationship between parameterization and the data-generating structure. The central scenarios preserve different quantities while changing a selected coordinate.

| Scenario | Quantity changed | Quantities retained |
|---|---|---|
| S3 | Marital margin | Employment conditional on marriage |
| S4 | Employment margin | Marriage conditional on employment |
| S5-M | Marital margin | Employment margin and odds ratio |
| S5-E | Employment margin | Marital margin and odds ratio |
| S5-C | Odds ratio | Both marginal distributions |

**Table 7. Selected controlled counterfactual results, maternal basis**

| Scenario | Parameterization | M-related | E-related | Association |
|---|---|---|---|---|
| S3 | Marriage-first | −388,910 | 0 | — |
| | Employment-first | −283,010 | −105,900 | — |
| | Mixed | −315,291 | −73,619 | 0 |
| S4 | Marriage-first | −41,683 | −126,852 | — |
| | Employment-first | 0 | −168,535 | — |
| | Mixed | −28,287 | −140,248 | 0 |
| S5-M | Marriage-first | −416,853 | 64,022 | — |
| | Employment-first | −352,832 | 0 | — |
| | Mixed | −352,832 | 0 | 0 |
| S5-E | Marriage-first | 0 | −146,308 | — |
| | Employment-first | 24,472 | −170,780 | — |
| | Mixed | 0 | −146,308 | 0 |
| S5-C | Marriage-first | 0 | −49,497 | — |
| | Employment-first | −49,497 | 0 | — |
| | Mixed | 0 | 0 | −49,497 |

These experiments demonstrate that the interpretation of a contribution depends critically on the quantities used to define the factors. When employment conditional on marriage is held constant, the marriage-first representation isolates the change in the marital margin. Conversely, when marriage conditional on employment is retained, the employment-first representation isolates the change in employment. When association changes while both marginal distributions remain fixed, the conditional representations attribute that change to a conditional factor. Mixed parameterization explicitly identifies it as a change in association. The experiments do not establish that one parameterization is universally preferable. Instead, they demonstrate why the parameterization must correspond to the counterfactual question of substantive interest.

### 6) Sensitivity of partial-identification assumptions

A further simulation varied the association structure of intermediate joint distributions while retaining a common allocation rule. Four generating scenarios were examined:

- G1: association fixed at the reference-period odds ratio.
- G2: association generated between the observed endpoint odds ratios.
- G3: intermediate joint probabilities generated within the Fréchet intervals.
- G4: intermediate probabilities generated near the feasible extremes.

The simulated reference contributions were calculated by applying the same Owen allocation to the generated intermediate distributions.

**Table 8. Inclusion rates of simulated reference contributions (%)**

| Basis | Method | G1 | G2 | G3 | G4 |
| --- | --- | --- | --- | --- | --- |
| Paternal | Conventional point-estimate envelope | 100.0 | 68.4 | 17.9 | 0.0 |
| | OR-between interval | 100.0 | 100.0 | 5.3 | 0.0 |
| | Fréchet outer interval | 100.0 | 100.0 | 100.0 | 100.0 |
| Maternal | Conventional point-estimate envelope | 100.0 | 53.2 | 7.7 | 0.0 |
| | OR-between interval | 100.0 | 100.0 | 31.3 | 0.0 |
| | Fréchet outer interval | 100.0 | 100.0 | 100.0 | 100.0 |

The inclusion rates are conditional on the specified simulation designs rather than estimates of real-world coverage probabilities. The 100% inclusion rate of the Fréchet outer interval follows from its construction. Similarly, complete inclusion under the OR-between generating scenario is expected for the corresponding restricted interval. The comparison nevertheless illustrates an important distinction between a sensitivity envelope based on a finite set of conventional point estimates and an identification region based on explicitly defined admissibility conditions. The former may substantially underrepresent the range of contributions compatible with the underlying information.

### 7) Retrospective diagnostics for parameterization selection

To provide empirical information relevant to association assumptions, annual joint distributions for 2000–2024 were used in retrospective reconstruction experiments. For each pair of years, both target-period margins were supplied, while an association measure estimated from the source period was retained. Reconstruction accuracy was measured by total variation distance, expressed in percentage points.

**Table 9. Retrospective joint-distribution reconstruction error**

| Basis | Horizon | Direction | OR | Phi | Lift |
| --- | --- | --- | --- | --- | --- |
| Paternal | 1 year | Forward | 0.300 | 0.331 | 0.449 |
| | 1 year | Reverse | 0.311 | 0.332 | 0.468 |
| | 5 years | Forward | 0.481 | 0.679 | 1.178 |
| | 5 years | Reverse | 0.515 | 0.680 | 1.163 |
| Maternal | 1 year | Forward | 0.544 | 0.566 | 0.586 |
| | 1 year | Reverse | 0.540 | 0.566 | 0.598 |
| | 5 years | Forward | 1.079 | 1.318 | 1.248 |
| | 5 years | Reverse | 1.087 | 1.348 | 1.383 |

*Note:* Comparisons are restricted to year pairs for which all three association measures yield feasible reconstructions.

The odds ratio provides the smallest mean total variation error in all eight comparisons. This empirical result supplements the theoretical advantage of variation independence. Nevertheless, the association measure producing the smallest joint-distribution error need not minimize the error of the aggregate response. For example, lift performs better than the odds ratio in some maternal-basis birth-scale comparisons. The appropriate empirical diagnostic should therefore correspond to the substantive research objective.

## 4. Conclusion and Implications

This study proposes a decomposition method based on mixed parameterization and partial identification to address uncertainty arising from alternative definitions and hierarchical relationships among factors. Conventional decomposition methods provide exact allocations of an observed aggregate change. However, exactness alone does not establish that the individual contributions have uniquely determined substantive meanings. The present framework separates two distinct operations: the construction of counterfactual states and the allocation of the resulting changes. Möbius inversion and Harsanyi dividends provide a common mathematical representation through which the distinction can be made explicit. Hierarchy changes alter the allocation of a given interaction structure, whereas parameterization changes can alter the counterfactual states and interaction components themselves. Mixed parameterization provides a symmetric and feasible representation when the research objective involves separating marginal distributions from their association. Its advantage is not that it is necessarily superior for every substantive question, but that it explicitly identifies what remains constant under each replacement. When the scientific question concerns the combined contribution of dependent factors, the quotient game and Owen allocation provide an invariant block-level contribution. The block-level result can therefore be reported without imposing a particular conditional direction within the block. When individual marginal contributions remain insufficiently determined, partial identification provides sharp bounds under explicitly stated admissibility conditions. The width of these bounds depends not only on uncertainty about the intermediate joint distribution but also on the interaction structure of the response function. The empirical analysis of Korean fertility change demonstrates the practical importance of these distinctions. Although marital composition consistently represents a major contribution to fertility decline, the magnitude of the marriage-related and employment-related contributions depends on the adopted parameterization and hierarchy. Nevertheless, the combined contribution of marital and employment composition remains invariant under the fixed block-allocation rule.

The results also demonstrate that the sign of an individual contribution may depend on additional association restrictions. In particular, the paternal-basis employment contribution is not sign-identified under broad Fréchet feasibility. Based on the theoretical and empirical findings, the following guidelines are proposed.

**Table 10. Recommended decomposition strategies by research objective**

| Research objective | Recommended approach |
| --- | --- |
| Changes in marriage while retaining employment patterns within marital states | Marriage-first conditional parameterization |
| Changes in employment while retaining marriage patterns within employment states | Employment-first conditional parameterization |
| Separate contributions of marginal distributions and association | Mixed parameterization |
| Combined contribution of dependent factors | Quotient-game Shapley or block-level Owen allocation |
| Individual marginal contributions under insufficient information about intermediate association | Partial identification |
| Contributions under uncertain precedence relationships | Unrestricted Shapley reference and hierarchy-sensitivity analysis |

The fundamental methodological principle is that parameterization should be selected according to the counterfactual question rather than according to computational convenience or the magnitude of the resulting contribution. The framework also provides a basis for extending decomposition analysis to more general categorical distributions and response functions. Extensions may incorporate multilevel categorical characteristics, alternative association coordinates, transportation polytopes, and statistical inference for partially identified parameters. The primary contribution of this study is therefore the development of an integrated analytical procedure through which researchers can distinguish representation-dependent contributions, invariant components, and assumption-dependent identification regions. It is hoped that the proposed approach will contribute to the methodological development of decomposition analysis in statistics, demography, sociology, economics, and related disciplines.

## Acknowledgments

This study draws particular inspiration from Kim and Strobino (1984) and Lee (2019). Professor Chulhee Lee's study introduced me to decomposition analysis in 2022, at a time when I was considering my future educational and professional direction. Following the equations presented in his paper and attempting to reproduce similar calculations provided the starting point for my interest in decomposition methodology. The work of Professor Young J. Kim, born Young Ja Kang, and Professor Donna M. Strobino subsequently encouraged me to think more deeply about the substantive organization of factors and the methodological implications of hierarchical relationships in decomposition analysis. Despite my limited proficiency in English, I found their 1984 article sufficiently fascinating to read it in its entirety. The questions raised by their work provided important intellectual inspiration for the present study. I would especially like to express my deepest respect for the late Professor Young J. Kim and my gratitude to Korean demographers and statisticians whose research has contributed to the development of these disciplines. I hope to continue learning, to make even a modest contribution to methodological research, and ultimately to become a member of society whose academic efforts can be of some benefit to others.

## Contact Me:

For questions, comments, corrections, or suggestions about this preprint, I would be very happy to hear from readers.

**Email:** ngc1275@naver.com

## Note on English and AI Assistance:

English is not my first language, and I am still developing my academic writing skills in English. In preparing this preprint, I used AI tools to assist with English translation.